\documentclass[aps,prl,10pt,nobibnotes,twocolumn,superscriptaddress,floatfix]{revtex4-2}
\usepackage{amsmath,amssymb,bm}
\usepackage{graphicx}
\ifdefined\pdfminorversion\pdfminorversion=7\relax\fi
\usepackage{color}
\IfFileExists{microtype.sty}{\usepackage{microtype}}{}
\usepackage[colorlinks=true,pdfstartview=Fit,linkcolor=blue,citecolor=blue,urlcolor=blue]{hyperref}
\graphicspath{{SOC_chiral_assets/}{../}}

\newif\ifdensityfigure
\IfFileExists{SOC_chiral_assets/fig_spin_density.pdf}{\densityfiguretrue}{\densityfigurefalse}

\newcommand{\paperheading}[1]{\par\emph{\textcolor{blue}{#1.--}}\enspace\ignorespaces}
\makeatletter
\newcommand{\keepciteorder}{\let\NAT@sort\z@}
\makeatother

\newif\ifshowrevisions
\showrevisionsfalse
\DeclareRobustCommand{\reviewchange}[1]{%
  \ifshowrevisions{\color{red}\hypersetup{citecolor=red,linkcolor=red}#1}\else#1\fi}

\begin{document}
\ifdefined\microtypesetup\microtypesetup{activate=false}\fi

\title{A relativistic origin of chirality}

\author{Yilin Han}
\thanks{These authors contributed equally to this work.}
\affiliation{Key Lab of advanced optoelectronic quantum architecture and measurement (MOE), Beijing Key Laboratory of Quantum Matter State Control and Ultra-Precision Measurement Technology, and School of Physics, Beijing Institute of Technology, Beijing 100081, China}

\author{Chaoxi Cui}
\thanks{These authors contributed equally to this work.}
\affiliation{Key Lab of advanced optoelectronic quantum architecture and measurement (MOE), Beijing Key Laboratory of Quantum Matter State Control and Ultra-Precision Measurement Technology, and School of Physics, Beijing Institute of Technology, Beijing 100081, China}

\author{Zhi-Ming Yu}
\email{zhiming\_yu@bit.edu.cn}
\affiliation{Key Lab of advanced optoelectronic quantum architecture and measurement (MOE), Beijing Key Laboratory of Quantum Matter State Control and Ultra-Precision Measurement Technology, and School of Physics, Beijing Institute of Technology, Beijing 100081, China}

\author{Yugui Yao}
\email{ygyao@bit.edu.cn}
\affiliation{Key Lab of advanced optoelectronic quantum architecture and measurement (MOE), Beijing Key Laboratory of Quantum Matter State Control and Ultra-Precision Measurement Technology, and School of Physics, Beijing Institute of Technology, Beijing 100081, China}

\begin{abstract}
Chirality is a fundamental concept and plays a central role in physics, chemistry and biology. In crystals, chirality is commonly associated with the spatial arrangement of atoms or magnetic moments. Here we show that chirality can also have a relativistic origin. Spin --orbit coupling, a relativistic interaction with no intrinsic handedness, can induce electronic chirality in a collinear magnet whose crystal structure and spin configuration are both achiral. This seemingly counterintuitive phenomenon arises because spin--orbit coupling ties the spin orientation to the crystal lattice, thereby breaking the symmetries that would otherwise forbid chirality. We identify {37} collinear spin point groups that permit relativistic chirality and divide them into ten classes according to its dependence on angular and spin--orbit coupling. To quantify this effect, we introduce a new and easily computable quantity based on the spin magnetization density. Our first-principles calculations reveal intrinsic relativistic chirality in the collinear antiferromagnet CaFeO\(_2\) and show that rotating the magnetization can reverse the chirality in the ferromagnet PtMnSb. Both the emergence and reversal of relativistic chirality are predicted to be experimentally detectable through natural optical activity. Beyond these two materials, high-throughput screening of materials databases identifies more than 400 candidates for relativistic chirality. Our work establishes a relativistic mechanism for the emergence of chirality and reveals a direct link between chirality and spin orientation, opening a general route to the magnetic control of chirality.
\end{abstract}
\maketitle

\paperheading{Introduction}
Chirality is a fundamental geometric property of matter~\cite{Kelvin1894,Whyte1958,Cahn1966}. It plays a central role across scientific disciplines, as exemplified by optical activity, enantioselective chemical reactions and molecular recognition~\cite{Harris1999,Peluso2022,Yan2024,Zhang2024Arylation,Wu2025Nitrogen,Oliveri2026}.
An object is chiral if it cannot be superimposed on its mirror image by rotations and translations~\cite{Kelvin1894,Harris1999,Barron2009}.
In solids, chirality is commonly associated with the spatial arrangement of atoms~\cite{Zhao2020Supertwisted,BenMoshe2021Te,Calavalle2022Te,Ji2024Spiral,Elmers2025CDW,Bousquet2025Structural,Fava2025Handedness,GutierrezAmigo2026NbOX2,Wei2026Superfluorescence}, such as  the atomic helices of opposite handedness in the two enantiomers of quartz~\cite{Glazer1986,Tanaka2008Quartz,Ueda2023Quartz}.
In magnetic systems, the relative orientations of spins at different lattice sites can likewise give rise to spin chirality~\cite{Taguchi2001SpinChirality,Kenzelmann2007Triangular,Marty2008Helicity,Nagaosa2010AHE,Song2022Multiferroic,CheongXu2022,Takagi2023Hall,Gao2024NOA,Song2025PWave,Shinada2026}.
We collectively refer to chirality arising from the spatial arrangement of atoms or magnetic moments as \emph{configurational chirality}.
In collinear magnets with achiral crystal structures, neither the atomic arrangement nor the spin configuration is chiral, and configurational chirality therefore vanishes.

Despite the diverse microscopic origins of chirality in solids, controlling chirality remains a challenge because chirality lacks a universal conjugate field.
In this respect, chirality differs from electric polarization and magnetization, which couple linearly to electric and magnetic fields, respectively.
Consequently, most approaches to controlling chirality rely on material-specific couplings~\cite{Fava2025Handedness,Yamasaki2007,Seki2008LiCu2O2,Saito2008,Finger2010MnWO4,Bordacs2012,Nii2017,Xu2020TiSe2,Jiang2020,Behera2022,Guo2022,Li2022SpinChirality,Zhao2023TaS2,Masuda2024,ZengPhoto2025,Ishitobi2026,Matsubara2026Scaling}.
A recent advance is the discovery of the piezochiral effect, which provides a general route to controlling structural chirality through strain~\cite{ZengPiezo2026}.

A key observation is that the emergence of chirality is fundamentally governed by symmetry.
Recent advances in spin-group theory~\cite{Liu2022SpinGroup,Smejkal2022SpinGroup,Jiang2024,Xiao2024,Chen2024,Chen2025Magnons,Liu2026OSSG} have deepened our understanding of magnetic symmetry in the nonrelativistic limit and provided a systematic framework for analysing the symmetry changes induced by relativistic effects.

\begin{figure}[tp]
\centering
\includegraphics[width=0.45\textwidth]{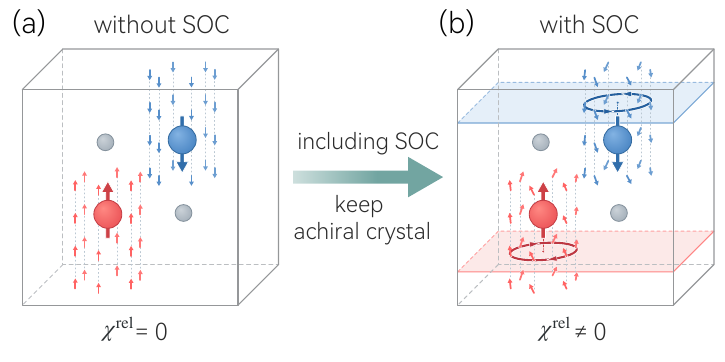}
\caption{Illustration of relativistic chirality in a collinear magnet with an achiral crystal structure. (a) Without SOC, spin magnetization density \(\mathbf m(\mathbf r)\) is everywhere collinear, yielding \(\chi^{\mathrm{rel}}=0\). (b) Illustration of a possible local twisting of \(\mathbf m(\mathbf r)\)  induced by SOC. The atomic moments remain collinear. The opposite circulations around the two antiparallel magnetic moments give rise to the same handedness and hence a finite \(\chi^{\mathrm{rel}}\).}
\label{fig:ill}
\end{figure}

Here we show that chirality can also have a relativistic origin.
Remarkably, the crystal structure, the collinear spin configuration and the relativistic interaction are each achiral, yet their combination can give rise to a chiral electronic state.
The physics underlying this seemingly counterintuitive phenomenon is that relativistic effects can change the symmetry of the magnetic state.
In the nonrelativistic limit, spins can rotate independently of the crystal lattice.
Spin-orbit coupling (SOC), a relativistic interaction, removes this freedom by coupling the spin orientation to the crystal axes.
As a result, the symmetry of the magnetic state depends on the relative orientation of two individually achiral constituents, the crystal lattice and the collinear spin configuration.
For certain moment orientations, the resulting symmetry reduction from a spin space group  to a magnetic space group can eliminate all symmetry operations that forbid chirality.
Microscopically, this relativistic chirality manifests itself in the spatial distribution of the spin magnetization density \(\mathbf m(\mathbf r)\). As illustrated in Fig.~\ref{fig:ill}, SOC can induce a local twisting of \(\mathbf m(\mathbf r)\), giving rise to a net helicity even though the atomic magnetic moments remain collinear.

The relativistic origin of chirality also offers a general route to its control through collective rotation of the magnetic moments.
Such a rotation preserves both the crystal structure and the relative alignment of the moments, yet it can induce, eliminate or even reverse chirality.
More fundamentally, the relativistic coupling between chirality and spin orientation enables an external magnetic field to control chirality, even though chirality is a time-reversal-even pseudoscalar and the magnetic field is a time-reversal-odd axial vector.
An external magnetic field can thus act as an effective conjugate field for chirality in a broad class of collinear magnets.

We establish the symmetry conditions for the emergence of relativistic chirality, and identify 37 collinear spin point groups (SPGs) that permit it.
To quantify this effect, we introduce a new and easily computable quantity  \(\chi^{\mathrm{rel}}\) based on the spin magnetization density.
The 37 SPGs fall into ten classes according to the angular dependence of relativistic chirality.
We further establish a direct relation between this angular dependence and the lowest symmetry-allowed order of \(\chi^{\mathrm{rel}}\) in SOC.
Our high-throughput screening of materials databases~\cite{Gallego2016,ZhouNJU} identifies more than 400 candidates.
Using first-principles calculations, we demonstrate the emergence of intrinsic relativistic chirality in CaFeO\(_2\) and its reversal through collective rotation of the magnetic moments in PtMnSb.
We further predict that both the emergence and reversal of relativistic chirality can be probed experimentally through natural optical activity (NOA).

\paperheading{Symmetry conditions for relativistic chirality}
To establish the relativistic origin of chirality, we consider collinear magnets with achiral crystal structures, thereby excluding configurational chirality.
We further require the magnetic state to be achiral in the nonrelativistic limit and determine the conditions under which SOC removes all symmetries that forbid chirality.

In the nonrelativistic limit, the symmetry of a magnet is described by a spin space group, in which spin rotations are independent of spatial rotations.
Thus, in collinear magnets, the symmetry constraints on chirality are independent of the spin orientation and are determined solely by the spatial projection of the spin space group~\cite{Cui2026}.
SOC couples the spins to the lattice and reduces the spin space group to a magnetic space group.
The surviving symmetries then depend on the orientation of the magnetic moments relative to the crystal axes.

Specifically, we consider a collinear magnet with SPG \(\mathcal S\).
Each element of \(\mathcal S\) is expressed in the form \([S\parallel R]\)~\cite{Liu2022SpinGroup,Smejkal2022SpinGroup}, where \(S\) and \(R\) denote spin and spatial operations, respectively.
Let \(G\) denote the spatial projection of \(\mathcal S\).
In the presence of SOC, the magnetic point group \(\cal M\) depends on the orientation of the common moment axis, represented by a unit vector \(\mathbf n\).
For any \(R\in G\), at least one of \(R\) and \(R\mathcal T\) belongs to \(\cal M\) if and only if \(R\mathbf n=\pm\mathbf n\), where \(\mathcal T\) denotes time reversal.

By definition, chirality changes sign under any improper spatial operation \(R\).
Since chirality is even under \(\mathcal T\), it also changes sign under \(R\mathcal T\).
Relativistic chirality is therefore symmetry-allowed if and only if
\begin{equation}
  R\mathbf n\neq\pm\mathbf n,\qquad
  \forall R\in G\ \mathrm{with}\ \det(R)=-1.
  \label{eq:criterion}
\end{equation}
This criterion depends solely on \(G\) and \(\mathbf n\).

In particular, if spatial inversion \(\mathcal P\) belongs to \(G\), either \(\mathcal P\) or \(\mathcal P\mathcal T\) belongs to \(\cal M\) for any moment orientation, precluding relativistic chirality.
This is because spin is even under \(\mathcal P\).
Other improper operations, such as mirror reflections and rotoinversions, can be broken by choosing a suitable moment orientation.
Once a chiral state emerges, each such operation maps it to a state of opposite handedness.
Thus, with the exception of \(\mathcal P\), the very symmetry operation that forbids chirality in the nonrelativistic limit provides a means of reversing it in the relativistic regime.

We apply the criterion in Eq.~\eqref{eq:criterion} to the 90 collinear SPGs~\cite{Liu2022SpinGroup,WangGroups}, and find that 27 SPGs, comprising 17 antiferromagnetic (AFM) and 10 ferromagnetic (FM) groups, allow relativistic chirality for generic moment orientations, as listed in Table~\ref{tab:angular-classes}.
Besides, there are 32 additional AFM SPGs beyond the original 90,  corresponding to the spin space groups  with  \(\mathcal T\tau\) symmetry. Here, \(\tau\) denotes a fractional translation.
Of these 32 SPGs, ten allow relativistic chirality,  which exactly are the 10 FM SPGs with additional \(\mathcal T\) symmetry (see Table~\ref{tab:angular-classes}).

\paperheading{Quantifying relativistic chirality}
Conventional measures of structural chirality~\cite{Harris1999,Oliveri2026} and spin chirality~\cite{Nagaosa2010AHE,Shinada2026,Katsura2005SpinCurrent,Rosch2026SpinTextures} vanish in collinear magnets with achiral crystal structures and therefore cannot capture relativistic chirality.
To quantify this effect, we note that SOC can modify the spatial distribution of the spin magnetization density even when the atomic moments remain collinear.
In particular, SOC can induce local spin components transverse to the common moment axis \(\mathbf n\), which can give rise to a finite helicity of the spin magnetization density.
Based on this observation, we introduce the helical chirality \(\chi^{\mathrm{rel}}\), a new and easily computable quantity to characterize relativistic chirality,
\begin{equation}
  \chi^{\mathrm{rel}}=\int_\Omega
  \mathbf m(\mathbf r)\cdot
  [\nabla\times\mathbf m(\mathbf r)]\,\mathrm d^3r,
  \label{eq:helicity}
\end{equation}
where \(\mathbf m(\mathbf r)\) is the local spin magnetization at position \(\mathbf r\), and \(\Omega\) denotes a unit cell.
The integrand  \(h(\mathbf r)=\mathbf m(\mathbf r)\cdot[\nabla\times\mathbf m(\mathbf r)]\) defines the local helicity density, {which satisfies the symmetry requirements for chirality.}
In the absence of SOC, \(\mathbf m(\mathbf r)=f(\mathbf r)\mathbf n\), where \(f(\mathbf r)\) is the signed spin magnetization along \(\mathbf n\), and \(h(\mathbf r)\) vanishes everywhere, as \(h(\mathbf r)=f(\mathbf r)\mathbf n\cdot[\nabla f(\mathbf r)\times\mathbf n]=0\), yielding \(\chi^{\mathrm{rel}}=0\).

Since relativistic chirality depends on both $\mathbf n$ and the strength of SOC, we  write \(\chi^{\mathrm{rel}}=\chi^{\mathrm{rel}}(\lambda,\mathbf n)\), where \(\lambda\) is a  parameter characterizing the SOC strength.
We first examine the symmetry constraints on the angular dependence of \(\chi^{\mathrm{rel}}\).
Since chirality is even under time reversal and odd under improper spatial operations, we have
\begin{equation}
  \chi^{\mathrm{rel}}(\lambda,-\mathbf n)
  =\chi^{\mathrm{rel}}(\lambda,\mathbf n),
  \label{eq:time}
\end{equation}
and
\begin{equation}
  \chi^{\mathrm{rel}}(\lambda,R\mathbf n)
  =\det(R)\chi^{\mathrm{rel}}(\lambda,\mathbf n),
  \qquad R\in G,
  \label{eq:space}
\end{equation}
which hold at any SOC strength.
To determine the allowed angular dependence, we expand \(\chi^{\mathrm{rel}}\) in real spherical harmonics~\cite{Cui2026},
\begin{equation}
  \chi^{\mathrm{rel}}(\lambda,\mathbf n)
  =\sum_{\ell=0}^{\infty}\sum_{m=1}^{2\ell+1}
    c_{\ell m}(\lambda)Y_{\ell m}(\mathbf n),
  \label{eq:harmonics}
\end{equation}
where \(c_{\ell m}(\lambda)\) are expansion coefficients.
Equation~\eqref{eq:time} restricts \(\ell\) to even integers, while Eq.~\eqref{eq:space} determines the allowed linear combinations of spherical harmonics at each \(\ell\).

An important consequence of Eq.~\eqref{eq:space} is that SPGs with the same spatial projection \(G\) impose identical symmetry constraints on \(\chi^{\mathrm{rel}}\).
The 37 SPGs identified above have ten distinct spatial projections and thus fall into ten angular response classes.
For each \(G\), we solve the symmetry constraints on the expansion coefficients \(c_{\ell m}(\lambda)\) in Eq.~\eqref{eq:harmonics}~\cite{SM}, and find that the lowest symmetry-allowed harmonic degree \(\ell_{\min}\) takes only three values, 2, 4 and 6 (see Table~\ref{tab:angular-classes}).
The role of mirror symmetry is particularly clear.
For \(G=\bar{4}2m\), the two diagonal mirror symmetries \(M_{110}\) and \(M_{1\bar{1}0}\) require \(\chi^{\mathrm{rel}}\) to vanish for \(n_x=\pm n_y\).
The lowest allowed harmonic is therefore proportional to \(n_x^2-n_y^2\).
For \(G=\bar{4}3m\), the six mirror symmetries require the lowest allowed harmonic to be of degree six and proportional to \((n_x^2-n_y^2)(n_y^2-n_z^2)(n_z^2-n_x^2)\).

\begin{table*}[!tp]
\caption{Angular dependence and SOC scaling of relativistic chirality.
The 37 SPGs hosting relativistic chirality are grouped by their spatial projection \(G\). The  SPGs with \(\mathcal T\) are termed \(\mathcal T\tau\)-AFM SPGs.
Here \(w=n_x+i n_y\), and \(a\) and \(b\) are two independent  material-specific  real coefficients.}
\label{tab:angular-classes}
\begin{ruledtabular}
\footnotesize
\setlength{\tabcolsep}{2pt}
\renewcommand{\arraystretch}{1.42}
\begin{tabular}{@{}llll@{\hspace{8.5pt}}l@{\hspace{5.5pt}}l@{\hspace{7pt}}l@{}}
\(G\) & Generators of \(G\)  &  {AFM SPGs} &  {FM (\(\mathcal T\tau\)-AFM) SPGs} & \(\ell_{\min}\) & SOC & \(\chi^{\mathrm{rel}}(\lambda,\mathbf n)\)  \\
\hline
\(m\) & \(m_y\)
 & \({}^{\bar{1}}m\mkern1mu {}^{\infty m}1\)
 & \({}^{1}m\mkern1mu {}^{\infty m}1\,{({}^{\bar{1}}1)}\)
 & 2 ($d$) & \(\lambda\) & \(\lambda \times n_y(a n_x+b n_z)\) \\
\(mm2\) & \(m_x,C_{2z}\)
 & \({}^{\bar{1}}m\mkern1mu {}^{\bar{1}}m\mkern1mu {}^{1}2\mkern1mu {}^{\infty m}1\), \({}^{1}m\mkern1mu {}^{\bar{1}}m\mkern1mu {}^{\bar{1}}2\mkern1mu {}^{\infty m}1\)
 & \({}^{1}m\mkern1mu {}^{1}m\mkern1mu {}^{1}2\mkern1mu {}^{\infty m}1\,{({}^{\bar{1}}1)}\)
 & 2 ($d$) & \(\lambda\) & \(\lambda \times a n_x n_y\) \\
\(\bar 4\) & \(\bar C_{4z}\)
 & \({}^{\bar{1}}\bar{4}\mkern1mu {}^{\infty m}1\)
 & \({}^{1}\bar{4}\mkern1mu {}^{\infty m}1\,{({}^{\bar{1}}1)}\)
 & 2 ($d$) & \(\lambda\) & \(\lambda \times [a(n_x^2-n_y^2)+2b n_x n_y]\) \\
\(\bar 4 2m\) & \(\bar C_{4z},C_{2x}\)
 & \({}^{1}\bar{4}\mkern1mu {}^{\bar{1}}2\mkern1mu {}^{\bar{1}}m\mkern1mu {}^{\infty m}1\),  \({}^{\bar{1}}\bar{4}\mkern1mu {}^{\bar{1}}2\mkern1mu {}^{1}m\mkern1mu {}^{\infty m}1\),  \({}^{\bar{1}}\bar{4}\mkern1mu {}^{1}2\mkern1mu {}^{\bar{1}}m\mkern1mu {}^{\infty m}1\)
 & \({}^{1}\bar{4}\mkern1mu {}^{1}2\mkern1mu {}^{1}m\mkern1mu {}^{\infty m}1\,{({}^{\bar{1}}1)}\)
 & 2 ($d$) & \(\lambda\) & \(\lambda \times a (n_x^2-n_y^2)\) \\
 \(4mm\) & \(C_{4z},m_x\)
 & \({}^{1}4\mkern1mu {}^{\bar{1}}m\mkern1mu {}^{\bar{1}}m\mkern1mu {}^{\infty m}1\),  \({}^{\bar{1}}4\mkern1mu {}^{1}m\mkern1mu {}^{\bar{1}}m\mkern1mu {}^{\infty m}1\)
 & \({}^{1}4\mkern1mu {}^{1}m\mkern1mu {}^{1}m\mkern1mu {}^{\infty m}1\,{({}^{\bar{1}}1)}\)
 & 4 ($g$) & \(\lambda^3\) & \(\lambda^3 \times a n_x n_y(n_x^2-n_y^2)\) \\
\(3m\) & \(C_{3z},m_x\)
 & \({}^{1}3\mkern1mu {}^{\bar{1}}m\mkern1mu {}^{\infty m}1\)
 & \({}^{1}3\mkern1mu {}^{1}m\mkern1mu {}^{\infty m}1\,{({}^{\bar{1}}1)}\)
 & 4 ($g$) & \(\lambda^3\) & \(\lambda^3 \times a n_z\,\mathrm{Re}(w^3)\) \\
\(\bar 6\) & \(\bar C_{6z}\)
 & \({}^{\bar{1}}\bar{6}\mkern1mu {}^{\infty m}1\)
 & \({}^{1}\bar{6}\mkern1mu {}^{\infty m}1\,{({}^{\bar{1}}1)}\)
 & 4 ($g$) & \(\lambda^3\) & \(\lambda^3 \times n_z[a\,\mathrm{Re}(w^3)+b\,\mathrm{Im}(w^3)]\) \\
 \(\bar 6m2\) & \(\bar C_{6z},m_x\)
 & \({}^{1}\bar{6}\mkern1mu {}^{\bar{1}}m\mkern1mu {}^{\bar{1}}2\mkern1mu {}^{\infty m}1\),  \({}^{\bar{1}}\bar{6}\mkern1mu {}^{1}m\mkern1mu {}^{\bar{1}}2\mkern1mu {}^{\infty m}1\),  \({}^{\bar{1}}\bar{6}\mkern1mu {}^{\bar{1}}m\mkern1mu {}^{1}2\mkern1mu {}^{\infty m}1\)
 & \({}^{1}\bar{6}\mkern1mu {}^{1}m\mkern1mu {}^{1}2\mkern1mu {}^{\infty m}1\,{({}^{\bar{1}}1)}\)
 & 4 ($g$) & \(\lambda^3\) & \(\lambda^3 \times  a n_z\,\mathrm{Re}(w^3)\) \\
\(6mm\) & \(C_{6z},m_x\)
 & \({}^{1}6\mkern1mu {}^{\bar{1}}m\mkern1mu {}^{\bar{1}}m\mkern1mu {}^{\infty m}1\),  \({}^{\bar{1}}6\mkern1mu {}^{1}m\mkern1mu {}^{\bar{1}}m\mkern1mu {}^{\infty m}1\)
 & \({}^{1}6\mkern1mu {}^{1}m\mkern1mu {}^{1}m\mkern1mu {}^{\infty m}1\,{({}^{\bar{1}}1)}\)
 & 6 ($i$) & \(\lambda^5\) & \(\lambda^5 \times a\,\mathrm{Im}(w^6)\) \\
\(\bar 4 3m\) & \(\bar C_{4z},C_{3[111]}\)
 & \({}^{\bar{1}}\bar{4}\mkern1mu {}^{1}3\mkern1mu {}^{\bar{1}}m\mkern1mu {}^{\infty m}1\)
 & \({}^{1}\bar{4}\mkern1mu {}^{1}3\mkern1mu {}^{1}m\mkern1mu {}^{\infty m}1\,{({}^{\bar{1}}1)}\)
 & 6 ($i$) & \(\lambda^5\) & \(\medmuskip=2mu\relax \lambda^5 \times a(n_x^2-n_y^2)(n_y^2-n_z^2)(n_z^2-n_x^2)\) \\
\end{tabular}
\end{ruledtabular}
\end{table*}

Interestingly, the angular dependence of \(\chi^{\mathrm{rel}}\) also reveals its leading-order dependence on SOC strength.
In general, higher-order SOC contributions can give rise to higher-degree spherical harmonics in the angular dependence of a physical quantity~\cite{Liu2026OSSG,Xiao2026HallNeel,Adams2018MnSi,Liu2025,Liu2026SOCResponse}.
For \(\chi^{\mathrm{rel}}\) as defined in Eq.~\eqref{eq:helicity}, we find that the lowest symmetry-allowed order in SOC, \(q_{\min}\), is directly related to \(\ell_{\min}\)~\cite{SM},
\begin{equation}
  q_{\min}=\ell_{\min}-1.
  \label{eq:soc-order}
\end{equation}
For a generic moment orientation, \(\chi^{\mathrm{rel}}\) is therefore expected to scale as \(\lambda\) for 15 of the 37 SPGs, as \(\lambda^3\) for another 15 and as \(\lambda^5\) for the remaining seven (Table~\ref{tab:angular-classes}).

\begin{figure}[!tbp]
\centering
\includegraphics[width=\columnwidth]{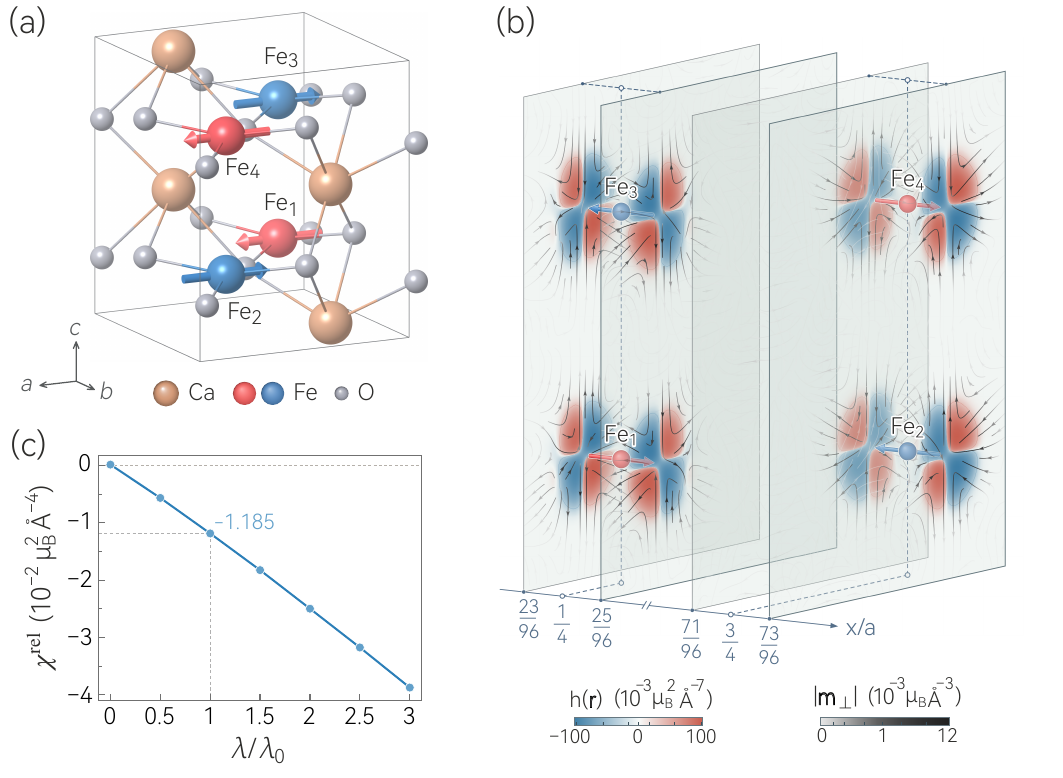}
\caption{Relativistic chirality in CaFeO\(_2\). (a) Crystal structure and magnetic configuration of CaFeO\(_2\). (b) Spatial distributions of  \(\mathbf m_\perp\) and the local helicity density \(h(\mathbf r)\) in the presence of SOC at the four \(yz\) planes. (c)  \(\chi^{\mathrm{rel}}\) as a function of the normalized SOC strength.}
\label{fig:cafeo2}
\end{figure}

\paperheading{Intrinsic relativistic chirality in CaFeO$_2$}
Guided by our symmetry analysis, we find that the layered G-type antiferromagnet CaFeO\(_2\)~\cite{Tassel2009,Yamauchi2014} exhibits intrinsic relativistic chirality in its  ground state.
The magnetic moments reside predominantly on the Fe sites and point along \(+x\) and \(-x\) on the two sublattices, respectively~\cite{SM}, as shown in Fig.~\ref{fig:cafeo2}(a).
The SPG of CaFeO\(_2\) has the spatial projection \(G=\bar{4}2m\).
The mirror symmetries of the crystal forbid structural chirality, while the collinear magnetic order gives rise to neither vector nor scalar spin chirality.
CaFeO\(_2\) therefore exhibits no configurational chirality.

All improper operations in \(G=\bar{4}2m\) map the \(x\) axis onto the \(y\) axis.
For \(\mathbf n\parallel[100]\), none of these operations, either alone or combined with \(\mathcal T\), remains a symmetry of the magnetic state in the presence of SOC.
Relativistic chirality is therefore symmetry-allowed according to Eq.~\eqref{eq:criterion}.
Furthermore, for \(G=\bar{4}2m\), we have \(\ell_{\min}=2\)  and hence \(q_{\min}=1\) (see Table~\ref{tab:angular-classes}).
The leading contribution to relativistic chirality thus takes the form $  \chi^{\mathrm{rel}}(\lambda,\mathbf n)\propto\lambda(n_x^2-n_y^2)$,
which reduces to \(\chi^{\mathrm{rel}}\propto\lambda\) for \(\mathbf n\parallel[100]\).

To understand the microscopic origin of relativistic chirality in CaFeO\(_2\), we examine the spatial distribution of the spin magnetization density.
Without SOC, \(\mathbf m(\mathbf r)\) has only an \(x\) component throughout the crystal.
SOC induces additional transverse components, \(m_y\) and \(m_z\), even though the atomic moments remain collinear.
To visualize these transverse components, we plot streamlines of \(\mathbf m_\perp=(m_y,m_z)\) on four \(yz\) planes within a single unit cell.
The arrows in Fig.~\ref{fig:cafeo2}(b) indicate the direction of \(\mathbf m_\perp\), and lighter streamlines correspond to smaller \(\lvert\mathbf m_\perp\rvert\).
The streamlines reveal a pronounced variation in the local spin direction both within and across the \(yz\) planes, indicating a local twisting of \(\mathbf m(\mathbf r)\)  around each Fe site.
This SOC-induced local twisting suggests a finite local chirality.

This local chirality can be measured by  the helicity density \(h(\mathbf r)\).
Importantly, \(h(\mathbf r)\) depends not only on the in-plane spin texture but also on the out-of-plane component \(m_x\) and the spatial variation of \(\mathbf m_\perp\) along \(x\).
The red and blue regions in Fig.~\ref{fig:cafeo2}(b) indicate positive and negative values of \(h\), respectively, with darker shades indicating larger \(\lvert h\rvert\).
Regions of opposite helicity occur around each Fe site, yet their contributions do not cancel upon integration over the entire unit cell.
At the physical SOC strength, we obtain \(\chi^{\mathrm{rel}}\simeq-1.19\times10^{-2}\,\mu_{\mathrm B}^2\,\text{\AA}^{-4}\).
This result directly demonstrates that an intrinsically achiral relativistic interaction can induce electronic chirality in a magnet with no configurational chirality.
Interestingly, the diagonal mirror symmetry that forbids chirality in CaFeO\(_2\) in the nonrelativistic limit now relates two energetically degenerate magnetic states with moment axes along \([100]\) and \([010]\), respectively.
These two magnetic states possess opposite chiralities.
Thus, SOC can generate chirality without favouring either handedness.

To confirm  the linear dependence of \(\chi^{\mathrm{rel}}\) on SOC strength in CaFeO\(_2\), we vary \(\lambda\) in our first-principles calculations while keeping the crystal structure and the moment orientations fixed.
As shown in Fig.~\ref{fig:cafeo2}(c), \(\chi^{\mathrm{rel}}\) vanishes at \(\lambda=0\), and its magnitude increases approximately linearly with \(\lambda\).
Remarkably,  this nearly linear dependence persists up to \(\lambda/\lambda_0=3\), where \(\lambda_0\) denotes the physical SOC strength of CaFeO\(_2\).

\begin{figure}[!tbp]
\centering
\includegraphics[width=\columnwidth]{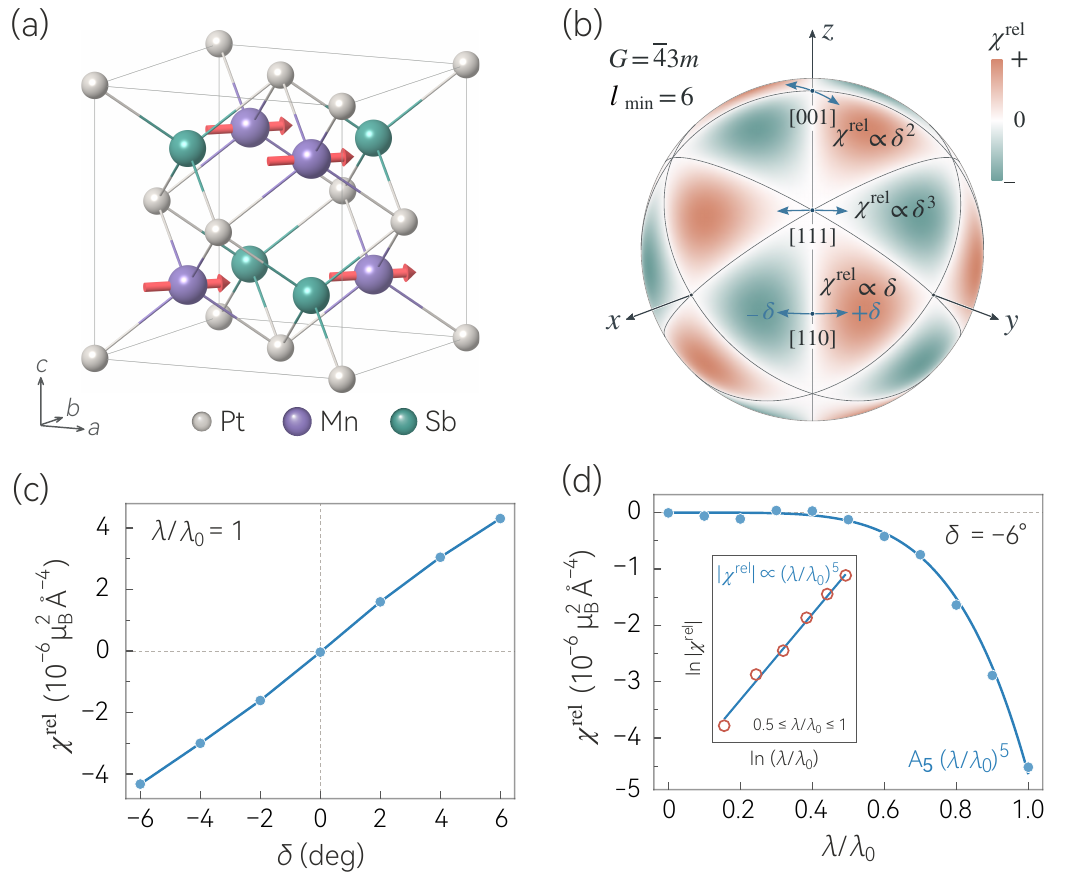}
\caption{Relativistic chirality in PtMnSb.
(a) Crystal structure and FM order of PtMnSb with the magnetization along \([110]\).
(b) Angular dependence of  \(\chi^{\mathrm{rel}}\) for \(G=\bar{4}3m\). Each point on the sphere represents a magnetization direction \(\mathbf n\).  For generic small tilts \(\delta\) away from \([110]\), \([001]\) and \([111]\), \(\chi^{\mathrm{rel}}\) scales as \(\delta\), \(\delta^2\) and \(\delta^3\), respectively.
(c)  \(\chi^{\mathrm{rel}}\) as a function of the in-plane tilt angle \(\delta\) from \([110]\) for realistic  SOC strength.
(d)  \(\chi^{\mathrm{rel}}\) as a function of the normalized SOC strength \(\lambda/\lambda_0\) at \(\delta=-6^\circ\). The solid curve is a fit to \(A_5(\lambda/\lambda_0)^5\) with \(A_5=-4.64\times10^{-6}\,\mu_{\mathrm B}^2\,\text{\AA}^{-4}\).}
\label{fig:materials}
\end{figure}

\paperheading{Switchable relativistic chirality in FM PtMnSb}
We next examine the angular dependence and SOC scaling of \(\chi^{\mathrm{rel}}\) in the cubic half-Heusler ferromagnet PtMnSb~\cite{Singh2024}.
The SPG of PtMnSb has the spatial projection \(G=\bar{4}3m\) [see Fig.~\ref{fig:materials}(a)].
For this symmetry class, \(\ell_{\min}=6\) and hence \(q_{\min}=5\) (see Table~\ref{tab:angular-classes}).
The leading contribution to relativistic chirality thus takes the form
\begin{equation}
  \chi^{\mathrm{rel}}(\lambda,\mathbf n)\propto\lambda^5(n_x^2-n_y^2)(n_y^2-n_z^2)(n_z^2-n_x^2).
  \label{eq:ptmnsb}
\end{equation}
The ground-state magnetization of PtMnSb lies along \([111]\)~\cite{SM}, for which relativistic chirality is forbidden by symmetry.
Its FM order, however, allows the magnetization to be readily reoriented by an external magnetic field, providing a means of inducing and controlling relativistic chirality.

The sensitivity of \(\chi^{\mathrm{rel}}\) to magnetization rotation depends strongly on the initial magnetization direction.
Along \([111]\), all three quadratic factors in Eq.~\eqref{eq:ptmnsb} vanish, giving rise to a cubic dependence of \(\chi^{\mathrm{rel}}\) on a generic small tilt, as shown in Fig.~\ref{fig:materials}(b).
Along \([110]\), however, only one factor vanishes, allowing \(\chi^{\mathrm{rel}}\) to vary linearly with the tilt angle.
We therefore choose \([110]\) as the initial magnetization direction.
For this orientation, the magnetic state preserves the combined symmetry \(M_{1\bar{1}0}\mathcal T\), which enforces \(\chi^{\mathrm{rel}}=0\).
We rotate the magnetization in the \(xy\) plane, writing \(\mathbf n=(\cos\varphi,\sin\varphi,0)\) with \(\varphi=\pi/4+\delta\).
Negative and positive \(\delta\) correspond to tilts towards \([100]\) and \([010]\), respectively.
Since \(M_{1\bar{1}0}\mathcal T\) relates the two orientations with opposite tilt angles, we have \(\chi^{\mathrm{rel}}(\lambda,\delta)=-\chi^{\mathrm{rel}}(\lambda,-\delta)\).
For small tilts and weak SOC, Eq.~\eqref{eq:ptmnsb}  gives \(\chi^{\mathrm{rel}}\propto\lambda^5\delta\).
At the physical SOC strength, our calculations confirm the linear dependence of \(\chi^{\mathrm{rel}}\) on \(\delta\) for small tilts and yield opposite chiralities for every pair of \(M_{1\bar{1}0}\mathcal T\)-related orientations [see Fig.~\ref{fig:materials}(c)].

We next examine the SOC dependence of \(\chi^{\mathrm{rel}}\) at a fixed tilt angle of \(\delta=-6^\circ\).
As shown in Fig.~\ref{fig:materials}(d), the calculated values are well described by a fit to \(A_5(\lambda/\lambda_0)^5\) with \(A_5=-4.64\times10^{-6}\,\mu_{\mathrm B}^2\,\text{\AA}^{-4}\), consistent with the symmetry analysis.

\begin{figure}[tb]
\centering
\graphicspath{{SM/}{SOC_chiral_assets/}{../}}
\includegraphics[width=\columnwidth]{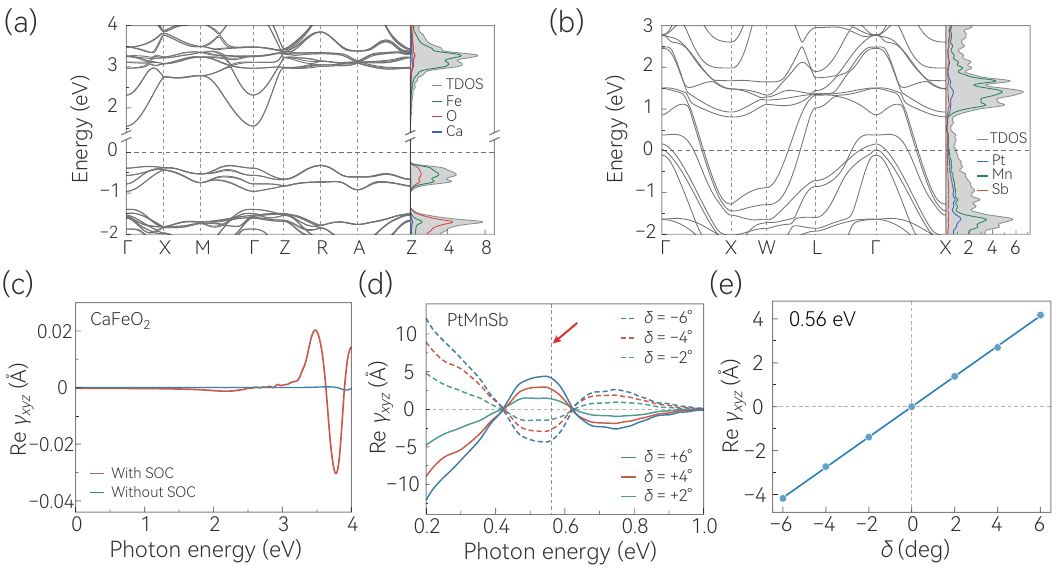}
\caption{Optical signatures of relativistic chirality in CaFeO\(_2\) and PtMnSb.
(a-b) Electronic band structures and densities of states (DOS) of (a) CaFeO\(_2\) and  (b) PtMnSb with \(\mathbf n\parallel[110]\).
(c) Real part of NOA tensor component \(\gamma_{xyz}\) of CaFeO\(_2\) with and without SOC for \(\mathbf n\parallel[100]\).
(d)  \(\mathrm{Re}\,\gamma_{xyz}\) of PtMnSb for different in-plane tilt angles \(\delta\) of the magnetization away from \([110]\).
(e) Linear dependence of \(\mathrm{Re}\,\gamma_{xyz}\) on \(\delta\) at a photon energy of \(0.56\)~eV, marked in  (d). }
\label{fig:optics}
\end{figure}

\paperheading{Optical signatures of relativistic chirality}
To probe the emergence and reversal of relativistic chirality experimentally, we propose measuring NOA~\cite{Bordacs2012,ZengPhoto2025,ZengPiezo2026,Masuda2021CuO}.
CaFeO\(_2\) is an insulator with a finite band gap, whereas PtMnSb is a metal with several bands crossing the Fermi level, as shown in Fig.~\ref{fig:optics}.
For both CaFeO\(_2\) and PtMnSb, we consider linearly polarized light propagating along \([001]\), for which the relevant component of the NOA tensor is \(\gamma_{xyz}(\omega)\)~{\keepciteorder\cite{Ossikovski2021OA,Zabalo2023,Urru2025,Tsirkin2018Te}}.
The NOA tensor is even under time reversal and antisymmetric in its first two indices, \(\gamma_{ijk}=-\gamma_{jik}\).
Consequently, the mirror reflection \(M_{1\bar{1}0}\), which interchanges \(x\) and \(y\), reverses the sign of \(\gamma_{xyz}\), just as it reverses the sign of \(\chi^{\mathrm{rel}}\).

In CaFeO\(_2\), the mirror symmetry \(M_{1\bar{1}0}\) in the nonrelativistic limit requires \(\gamma_{xyz}=0\).
For \(\mathbf n\parallel[100]\), the inclusion of SOC breaks this mirror symmetry, lifting the constraint and allowing a finite \(\gamma_{xyz}\).
As shown in Fig.~\ref{fig:optics}(c), our calculations confirm that \(\mathrm{Re}\,\gamma_{xyz}\) vanishes at \(\lambda=0\) but becomes finite for \(\lambda\neq0\), reaching approximately \(-0.03\)~\AA\ at a photon energy of \(3.8\)~eV for \reviewchange{\(\lambda=\lambda_0\)}.
The emergence of \(\gamma_{xyz}\) thus provides a direct experimental signature of intrinsic relativistic chirality in CaFeO\(_2\).

In PtMnSb, NOA further provides a means of detecting chirality reversal.
The combined operation \(M_{1\bar{1}0}\mathcal T\) relates the two in-plane magnetization directions tilted by \(\pm\delta\) from \([110]\), giving $
  \gamma_{xyz}(\omega,+\delta)=-\gamma_{xyz}(\omega,-\delta)$.
Both \(\gamma_{xyz}\) and \(\chi^{\mathrm{rel}}\) vanish at \(\delta=0\) and reverse sign as the magnetization rotates across \([110]\), as shown in Fig.~\ref{fig:optics}(d).
At a photon energy of \(0.56\)~eV, our calculations show that \(\mathrm{Re}\,\gamma_{xyz}\) linearly scales with the tilt angle \(\delta\) [see Fig.~\ref{fig:optics}(e)], changing from  \(1.4\)~\AA\ at \(\delta=2^\circ\) to \(4.2\)~\AA\ at \(\delta=6^\circ\).

\paperheading{Discussions}
In this work, we have shown that chirality can have a relativistic origin.
Although SOC has no intrinsic handedness, it can induce electronic chirality in a collinear magnet with no configurational chirality.
Our symmetry analysis identifies 37 collinear SPGs that permit relativistic chirality and divides them into ten classes according to its angular dependence.
First-principles calculations demonstrate the emergence of intrinsic relativistic chirality in CaFeO\(_2\) and its reversal through magnetization rotation in PtMnSb.

Both CaFeO\(_2\) and PtMnSb have been synthesized experimentally~\cite{Tassel2009,Singh2024}.
In particular, (001)-oriented epitaxial films of both materials have been grown~\cite{Inoue2010,Kautzky1995}, allowing the proposed NOA measurements to be performed.
In CaFeO\(_2\), the two magnetic states with \(\mathbf n\parallel[100]\) and \(\mathbf n\parallel[010]\) are expected to exhibit opposite optical rotations, providing an additional experimental test of relativistic chirality.
For PtMnSb, the calculated bulk rotatory power at \(0.56\)~eV and \(|\delta|=6^\circ\) corresponds to an estimated polarization rotation of \(34\,\mu\mathrm{rad}\) for a 20-nm-thick film~\cite{SM},  within the reported sensitivity of infrared polarimetry~\cite{Rhee2009VORD,Acbas2009Faraday,Crassee2011Graphene,Peng2023DualComb}.
These results suggest that both the emergence and reversal of relativistic chirality can be tested experimentally.

Relativistic chirality is expected to occur in a broad range of magnetic materials.
Our high-throughput screening of materials databases~\cite{Gallego2016,ZhouNJU} identifies more than 400 candidates~\cite{SM}.
The lowest symmetry-allowed order of \(\chi^{\mathrm{rel}}\) in SOC further guides the search for materials with large relativistic chirality.
In particular, materials in which \(\chi^{\mathrm{rel}}\) scales linearly with SOC strength may exhibit appreciable chirality even in the weak-SOC regime.
For materials with a higher-order dependence on SOC, the presence of heavy elements may substantially enhance the response.
More broadly, relativistic effects establish a direct link between chirality and spin orientation, and  offer a general route to control chirality through collective rotation of the magnetic moments.

\textit{Note added.} Recently, we became aware of a parallel study by Yu~\textit{et~al.}~\cite{Yu2026} on the spin-group classification of magnetic-order orientation enantiomers in collinear magnets.

\acknowledgments
\paperheading{Acknowledgments}
This work is supported by National Key R\&D Program of China (Grant No. 2025YFA1411200),  the National Natural Science Foundation of China (Grants No. 125B2096, No. 12474040, No. 12504107, No. 12234003).

\ifdefined\microtypesetup\microtypesetup{activate=true}\fi
\bibliography{mybib}
\end{document}


\title{Supplemental Material for ``A relativistic origin of chirality''}

\author{Yilin Han}
\thanks{These authors contributed equally to this work.}
\affiliation{Key Lab of advanced optoelectronic quantum architecture and measurement (MOE), Beijing Key Laboratory of Quantum Matter State Control and Ultra-Precision Measurement Technology, and School of Physics, Beijing Institute of Technology, Beijing 100081, China}

\author{Chaoxi Cui}
\thanks{These authors contributed equally to this work.}
\affiliation{Key Lab of advanced optoelectronic quantum architecture and measurement (MOE), Beijing Key Laboratory of Quantum Matter State Control and Ultra-Precision Measurement Technology, and School of Physics, Beijing Institute of Technology, Beijing 100081, China}

\author{Zhi-Ming Yu}
\email{zhiming\_yu@bit.edu.cn}
\affiliation{Key Lab of advanced optoelectronic quantum architecture and measurement (MOE), Beijing Key Laboratory of Quantum Matter State Control and Ultra-Precision Measurement Technology, and School of Physics, Beijing Institute of Technology, Beijing 100081, China}

\author{Yugui Yao}
\email{ygyao@bit.edu.cn}
\affiliation{Key Lab of advanced optoelectronic quantum architecture and measurement (MOE), Beijing Key Laboratory of Quantum Matter State Control and Ultra-Precision Measurement Technology, and School of Physics, Beijing Institute of Technology, Beijing 100081, China}

\maketitle
\tableofcontents
\newpage

\section{Ten angular response classes of relativistic chirality}
\label{sec:harmonics}

\begin{figure}[!htb]
 \centering
 \includegraphics[width=\linewidth]{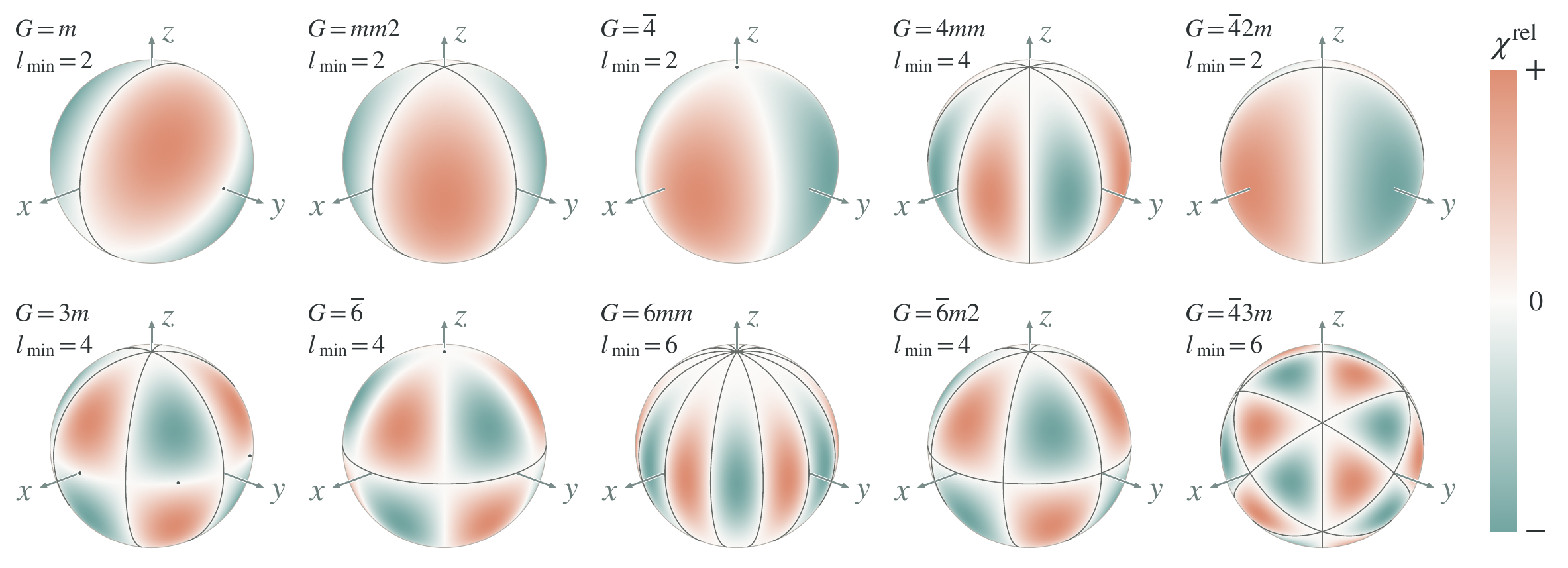}
 \caption{Leading angular dependence of relativistic chirality for each of the ten classes.
 Each point on a sphere represents a moment direction~$\nvec$.
 For illustration, we set the material-dependent coefficients to $a=+1$ and $b=+1$.
 Orange and teal indicate positive and negative values, respectively.
 Dark curves and dots mark directions where symmetry enforces zero chirality at every harmonic degree.}
 \label{fig:spheres}
\end{figure}

Collinear spin point groups (SPGs) with the same spatial projection $G$ impose identical constraints on the angular dependence of relativistic chirality $\chirel$.
The 37 SPGs (27 without \reviewchange{$\mathcal T$} symmetry and ten with it) thus fall into ten angular response classes, one for each distinct $G$.
To find $\ell_{\min}$, we test successive even degrees in Eq.~(5) of the main text until a nonzero linear combination of spherical harmonics satisfies Eq.~(4) for every generator of $G$ listed in Table~I of the main text.
\reviewchange{For each class, we plot the lowest-degree symmetry-allowed angular function from Table~I of the main text on the unit sphere of moment directions $\nvec$ (Fig.~\ref{fig:spheres}).
The colors illustrate how the sign and relative magnitude of the leading contribution to $\chirel$ vary with  $\nvec$.}

\clearpage
\section{Harmonic degree and SOC order of relativistic chirality}
\label{sec:scaling}

\subsection{Equivariance under pure spin rotations}
\label{sec:soc-rotations}

We consider a collinear magnet with common moment axis $\nvec$ and spin-orbit coupling (SOC). To derive the relation between the degree $\ell$ of a spherical harmonic and the order $q$ in SOC, we write the Hamiltonian in the general form
\[
 H(\nvec,\lambda X)=H_0+M\nvec\cdot\boldsymbol{\sigma}+\lambda X.
\]
Here, $H_0$ is the spin-independent part of the Hamiltonian and thus commutes with all operators acting solely in spin space. $M$ is the collinear exchange field, and $\lambda$ denotes the SOC strength. The SOC term can be written as
\[
 \lambda X=\lambda\sum_{i=1}^{3} A_i\otimes\sigma_i ,
\]
where $A_i$ acts in orbital space and $\sigma_i$ is a Pauli matrix acting in spin space~\cite{Liu2025Multipolar,Liu2026Oriented,Liu2026RigidBody}. Under a global spin rotation $S\in\mathrm{SO}(3)$, we have
\[
H(S\nvec,\lambda U_S X U_S^\dagger)=U_S H(\nvec,\lambda X)U_S^\dagger .
\]
Thus, a unitary transformation $U_S$ in spin space relates the system with  moment axis $\nvec$ and  $\lambda X$ to that with $S\nvec$ and  $\lambda U_S X U_S^\dagger$. Under $U_S$, a physical quantity $F$ of spin rank $J_F$ satisfies
\begin{equation}
 F(S\nvec,\lambda U_S X U_S^\dagger)=D^{(J_F)}(S)F(\nvec,\lambda X).
 \label{eq:cov}
\end{equation}
Here, $D^{(J_F)}(S)$ represents the rotation $S$ in the irreducible representation labeled by $J_F$ and specifies how the physical quantity transforms.
For example, the total energy $E$ is a one-dimensional scalar with $J_F=0$. Since it  is invariant under the simultaneous transformations of $\nvec$ and $X$ induced by $U_S$, one has
\begin{equation}
 E(S\nvec,\lambda U_S X U_S^\dagger)=E(\nvec,\lambda X), \qquad D^{(J_E)}(S)=1=D^{(0)}(S).
\end{equation}
The spin magnetization density $\mvec$ (with $J_F=1$) transforms as $\mvec\mapsto S\mvec$ under $U_S$. We thus have
\begin{equation}
 \mvec(S\nvec,\lambda U_S X U_S^\dagger)=S\mvec(\nvec,\lambda X), \qquad D^{(J_{\mvec})}(S)=S=D^{(1)}(S).
\end{equation}

\subsection{Relation between \texorpdfstring{$\ell$ and $q$}{ell and q}}
\label{sec:soc-harmonics}

In this section, we examine the relation between the degree $\ell$ of a spherical harmonic in the expansion of a physical quantity $F$ and the order $q$ in SOC.

Expanding $F$ in real spherical harmonics of $\nvec$ and in a Taylor series about $\lambda$, we obtain
\begin{equation}
 F(\nvec,\lambda X)=\sum_{q=0}^{\infty}\lambda^q
 \sum_{\ell=0}^{\infty}\sum_{m=1}^{2\ell+1}
 F_{\ell m}^{(q)}(X)Y_{\ell m}(\nvec).
 \label{eq:expansion}
\end{equation}
Here, $Y_{\ell m}(\nvec)$ denotes a real spherical harmonic of degree $\ell$, and $m=1,\ldots,2\ell+1$ labels the basis functions at fixed $\ell$. For the expansion in $\lambda$, we have
\[
 F_{\ell m}^{(q)}(X)=\left.\frac{1}{q!}\frac{\mathrm d^q F_{\ell m}(\lambda X)}{\mathrm d\lambda^q}\right|_{\lambda=0}.
\]
Thus, $F_{\ell m}^{(q)}(X)$ characterizes the $q$th-order response of the spherical harmonic coefficient $F_{\ell m}(\lambda X)$ to SOC.

We substitute Eq.~\eqref{eq:expansion} into Eq.~\eqref{eq:cov} and use the transformation law of real spherical harmonics,
\[
 Y_{\ell m}(S\nvec)=\sum_{m'=1}^{2\ell+1} D^{(\ell)}_{mm'}(S)Y_{\ell m'}(\nvec),
\]
where $D^{(\ell)}(S)$ represents the rotation $S$ in the basis of real spherical harmonics of degree $\ell$~\cite{Cui2026Equivariant}.
We obtain
\begin{equation}
 \sum_{q,\ell,m}\lambda^q
 \left[\sum_{m'}D^{(\ell)}_{m'm}(S)F_{\ell m'}^{(q)}(U_S X U_S^\dagger)\right]Y_{\ell m}(\nvec)
 =
 \sum_{q,\ell,m}\lambda^q D^{(J_F)}(S)F_{\ell m}^{(q)}(X)Y_{\ell m}(\nvec).
 \label{eq:expanded-cov}
\end{equation}

Since this equality holds for all sufficiently small $\lambda$ and all moment orientations $\nvec$, the coefficients of $\lambda^qY_{\ell m}(\nvec)$ on the two sides must agree. We thus obtain
\[
 \sum_{m'}D^{(\ell)}_{m'm}(S)F_{\ell m'}^{(q)}(U_S X U_S^\dagger)
 =D^{(J_F)}(S)F_{\ell m}^{(q)}(X).
\]
When we multiply both sides by $D^{(\ell)}_{nm}(S)$ and sum over $m$, the left-hand side reduces by orthogonality to $F_{\ell n}^{(q)}(U_S X U_S^\dagger)$, as
\[
 \sum_{m}\sum_{m'}D^{(\ell)}_{nm}(S)D^{(\ell)}_{m'm}(S)F_{\ell m'}^{(q)}(U_S X U_S^\dagger)
 =\sum_{m'}\delta_{nm'}F_{\ell m'}^{(q)}(U_S X U_S^\dagger)=F_{\ell n}^{(q)}(U_S X U_S^\dagger).
\]
Relabeling $n$ as $m$ and $m$ as $m'$ then yields the following equivariance relation for $F_{\ell m}^{(q)}$, analogous to Eq.~\eqref{eq:cov},
\begin{equation}
 F_{\ell m}^{(q)}(U_S X U_S^\dagger)
 =\sum_{m'}D^{(\ell)}_{mm'}(S)D^{(J_F)}(S)F_{\ell m'}^{(q)}(X).
 \label{eq:coeff-cov}
\end{equation}

We first consider the left-hand side of Eq.~\eqref{eq:coeff-cov}. Since the rotated SOC term can be expressed as
\[
 \lambda U_S X U_S^\dagger=\sum_{ij}\lambda S_{ji}\,A_i\otimes\sigma_j ,
\]
we can regard the harmonic coefficient $F_{\ell m}$ as a function of the  SOC parameters $\lambda S_{ji}$~\mbox{\cite{Liu2025Multipolar,Liu2026SOCResponse}}. Assuming that $F_{\ell m}$ is jointly analytic in these parameters at zero SOC, we expand it in a multivariate Taylor series about this point. Extracting the coefficient of $\lambda^q$, we obtain
\begin{equation}
 F_{\ell m}^{(q)}(U_S X U_S^\dagger)
 =\sum_{\alpha}
 W_{\ell m;\alpha}^{(q)}
 S_{j_1i_1}\cdots S_{j_qi_q} .
 \label{eq:match}
\end{equation}
Here, $\alpha=(i_1,j_1,\ldots,i_q,j_q)$ is a composite index. The coefficient
\[
 W_{\ell m;\alpha}^{(q)}=\left.\frac{1}{q!}\frac{\partial^q F_{\ell m}}{\partial S_{j_1i_1}\cdots\partial S_{j_qi_q}}\right|_{S=0}
\]
in the Taylor expansion  is independent of the rotation $S$.

Note that each term on the right-hand side of Eq.~\eqref{eq:match} contains a product of $q$ rotation matrix elements. Since $S=D^{(1)}(S)$, this product is a matrix element of the $q$-fold direct product of $D^{(1)}$. Its Clebsch--Gordan (CG) decomposition \reviewchange{gives~\cite{Varshalovich1988Angular}}
\[
 S_{j_1i_1}\cdots S_{j_qi_q}
 =\sum_{J=0}^{q}\sum_{ab}
 K_{\alpha;Jab}^{(q)}D_{ab}^{(J)}(S).
\]
The CG coefficients determine $K^{(q)}$ independently of the rotation $S$. Since each factor carries $J=1$, the largest angular momentum in the direct product is $q$.

Substituting this result into Eq.~\eqref{eq:match} and collecting terms belonging to the same irreducible representation, we can write the left-hand side of Eq.~\eqref{eq:coeff-cov} as
\begin{equation}
 F_{\ell m}^{(q)}(U_S X U_S^\dagger)
 =\sum_{J=0}^{q}\sum_{ab}
 \mathcal P_{\ell m;Jab}^{(q)}D_{ab}^{(J)}(S).
 \label{eq:cg-left}
\end{equation}
with
\[
 \mathcal P_{\ell m;Jab}^{(q)}
 =\sum_{\alpha}
 W_{\ell m;\alpha}^{(q)}
 K_{\alpha;Jab}^{(q)}.
\]

Similarly, the factor $D_{mm'}^{(\ell)}(S)D^{(J_F)}(S)$ on the right-hand side of Eq.~\eqref{eq:coeff-cov} corresponds to the direct product $D^{(\ell)}\otimes D^{(J_F)}$. The CG decomposition yields irreducible representations with \mbox{$|\ell-J_F|\leq J\leq\ell+J_F$}. We thus have
\[
 D_{mm'}^{(\ell)}(S)D^{(J_F)}(S)
 =\sum_{J=|\ell-J_F|}^{\ell+J_F}\sum_{ab}
 L_{mm';Jab}^{(\ell,J_F)}D_{ab}^{(J)}(S).
\]
The \emph{matrix} $L^{(\ell,J_F)}$ is determined by the CG coefficients and is independent of $S$.

Substituting this decomposition into Eq.~\eqref{eq:coeff-cov} and collecting terms belonging to the same irreducible representation $D^{(J)}(S)$, we can write the right-hand side of Eq.~\eqref{eq:coeff-cov} as
\begin{equation}
 \sum_{m'}D_{mm'}^{(\ell)}(S)D^{(J_F)}(S)F_{\ell m'}^{(q)}(X)
 =\sum_{J=|\ell-J_F|}^{\ell+J_F}\sum_{ab}
 \mathcal Q_{\ell m;Jab}^{(q)}D_{ab}^{(J)}(S).
 \label{eq:cg-right}
\end{equation}
The coefficient
\[
 \mathcal Q_{\ell m;Jab}^{(q)}
 =\sum_{m'}L_{mm';Jab}^{(\ell,J_F)}F_{\ell m'}^{(q)}(X)
\]
is likewise independent of~$S$.

Combining Eqs.~\eqref{eq:coeff-cov}, \eqref{eq:cg-left}, and~\eqref{eq:cg-right}, we obtain
\begin{equation}
 \sum_{J=0}^{q}\sum_{ab}
 \mathcal P_{\ell m;Jab}^{(q)}D_{ab}^{(J)}(S)
 =
 \sum_{J=|\ell-J_F|}^{\ell+J_F}\sum_{ab}
 \mathcal Q_{\ell m;Jab}^{(q)}D_{ab}^{(J)}(S).
 \label{eq:compare}
\end{equation}
This equality holds for an arbitrary rotation $S$, and both sides depend on $S$ only through the matrix elements $D_{ab}^{(J)}(S)$. When $q<|\ell-J_F|$, the two sides have no irreducible representation in common, so the Schur orthogonality relations imply that both must vanish identically~\reviewchange{\cite{Varshalovich1988Angular}}.
It follows that for a physical quantity $F$ of spin rank $J_F$, the expansion coefficient $F_{\ell m}^{(q)}(X)$ can be nonzero only if
\begin{equation}
q\geq|\ell-J_F|.
 \label{eq:general}
\end{equation}
Thus, at order $q$ in SOC, the selection rule allows only spherical harmonics of degree up to $q+J_F$.

\subsection{Lowest symmetry-allowed order of relativistic chirality in SOC}
\label{sec:soc-order}

In this section, we apply the general relation derived above to the helical chirality $\chirel$, which characterizes relativistic chirality.

Equation~(2) of the main text defines the helical chirality in terms of the spin magnetization density $\mvec(\mathbf r)$ in the unit cell $\Omega$,
\begin{equation}
 \chirel(\lambda,\nvec)=
 \int_\Omega \mvec(\mathbf r)\cdot[\nabla\times\mvec(\mathbf r)]\,\mathrm d^3r .
 \label{eq:chi}
\end{equation}
$\chirel$ is a pseudoscalar under spatial transformations. A pure spin rotation acts on $\mvec$ and leaves the spatial derivative $\partial_j$ unchanged. To distinguish the spatial and spin indices, we group the terms in the integrand by the direction of differentiation and write
\begin{equation}
 \mvec\cdot(\nabla\times\mvec)
 =\sum_{ijk}\epsilon_{ijk}m_i\partial_jm_k
 =\sum_j[\partial_j\mvec\times\mvec]_j .
 \label{eq:eps}
\end{equation}
Next, with $j$ denoting the direction of differentiation and $a$ the spin component of the cross product, we rewrite the chirality as the trace of a matrix $C$,
\begin{equation}
 C_{ja}=\int_\Omega [\partial_j\mvec\times\mvec]_a\,\mathrm d^3r,
 \qquad \chirel=\sum_j C_{jj}=\operatorname{Tr} C .
 \label{eq:trace}
\end{equation}
Under a pure spin rotation $\mvec\mapsto S\mvec$, the rotation matrix $S$ is independent of position, so that $\partial_j(S\mvec)=S\partial_j\mvec$. Using the transformation law of the cross product, we obtain
\begin{equation}
 C'_{ja}=\int_\Omega[(S\partial_j\mvec)\times(S\mvec)]_a\,\mathrm d^3r
 =\sum_b S_{ab} C_{jb}.
 \label{eq:spin}
\end{equation}
Comparing Eqs.~\eqref{eq:spin} and~\eqref{eq:cov}, we find that $C$ has spin rank $J_C=1$.
Our  symmetry analysis in the main text has fixed the lowest allowed harmonic degree in  $\chirel$ as  $\ell_{\min}=2, 4, 6$.
Then, the lowest symmetry-allowed order  in SOC of $\chirel$ can be directly obtained from Eq.~\eqref{eq:general}, given as
\begin{equation}
q_{\min}=\ell_{\min}-J_C=\ell_{\min}-1.
 \label{eq:result}
\end{equation}


\section{Density functional theory calculations}
\label{sec:dft}

\subsection{Methods}
\label{sec:dft-methods}

We performed density functional theory (DFT) calculations in VASP~\cite{VASP} using the projector augmented-wave method~\cite{PAW} and the Perdew--Burke--Ernzerhof exchange-correlation functional~\cite{PBE}.
For the chirality calculations, we used a plane-wave cutoff of 600~eV, a $\Gamma$-centered $15\times15\times15$ $k$-point mesh, and an electronic convergence threshold of $10^{-8}$~eV.
For each moment direction, we performed self-consistent calculations with the lattice constants and atomic positions held fixed.
Using the three Cartesian components of the spin magnetization density $\mvec(\mathbf r)$ extracted from the VASP \texttt{CHGCAR} file, we evaluated the local helicity density $h(\mathbf r)=\mvec(\mathbf r)\cdot[\nabla\times\mvec(\mathbf r)]$ on the real-space grid and integrated it over the unit cell to obtain $\chirel$ [Eq.~\eqref{eq:chi}].

For \CaFe{}, we used a \href{https://magdatabase.nju.edu.cn/cif/icsd_246244/113_U_LR_Z5_2_4.cif}{16-atom magnetic cell} ($a=b=5.5068$~\AA, $c=6.7104$~\AA) and applied $U_{\mathrm{eff}}=4$~eV to the Fe $3d$ states~\cite{Dudarev}.
To calculate the electronic structure of PtMnSb, we used a three-atom primitive cell with $a=b=c=4.3841$~\AA\ and $\alpha=\beta=\gamma=60^\circ$.
Figure~3(a) of the main text shows the corresponding 12-atom conventional cubic cell ($a_{\mathrm{cub}}=6.20$~\AA~\cite{Singh2024}) with Pt at the origin.
In the experimental $C1_b$ structure used in the main text~\cite{Masumoto1970,deGroot1984}, Pt, Mn, and Sb occupy Wyckoff sites $4c$, $4b$, and $4a$, respectively, with Sb at the origin.
Our high-throughput screening of the Nanjing University (NJU) database, however, identified a different ordering with Pt, Mn, and Sb on $4b$, $4a$, and $4c$, respectively (\href{https://magdatabase.nju.edu.cn/detail.html?id=icsd_057421}{NJU~057421}).
These orderings may represent distinct crystallographic phases. Both have $G=\bar43m$ and allow relativistic chirality for generic magnetization directions.
For the angular scan of the experimental structure, we constrained only the Mn moment direction, taking $\nvec=(\cos\varphi,\sin\varphi,0)$ with $\varphi=\pi/4+\delta$.
Negative and positive $\delta$ denote rotations from $[110]$ toward $[100]$ and $[010]$, respectively.

\subsection{Magnetic ground states of \texorpdfstring{CaFeO$_2$}{CaFeO2} and PtMnSb}
\label{sec:energies}

We now determine the magnetic ground states of the two materials discussed in the main text.
We use Cartesian $(x,y,z)$ coordinates instead of fractional coordinates to specify the five moment directions $[100]$, $[010]$, $[001]$, $[110]$, and $[111]$.
Neutron diffraction established G-type antiferromagnetic order in \CaFe{}~\cite{Tassel2009}.
Previous calculations found an easy $ab$ plane with nearly degenerate $[100]$ and $[110]$ orientations~\cite{Yamauchi2014}.
Our calculations confirm the weak in-plane anisotropy and place the symmetry-equivalent $[100]$ and $[010]$ states lowest in energy (Table~\ref{tab:energy-cafeo2}).
We chose $[100]$ for the ground-state chirality calculations in the main text.
For ferromagnetic PtMnSb, Singh \textit{et al.}~\cite{Singh2024} observed magnetic saturation in single crystals with the field along $[111]$.
We find that $[111]$ has the lowest energy among the five directions considered (Table~\ref{tab:energy-ptmnsb}).
We centered the angular scan on $[110]$, where $\chirel$ crosses zero linearly with the in-plane tilt $\delta$ (Fig.~\ref{fig:spheres}, $G=\bar43m$).


\clearpage
\begin{table}[!htb]
\caption{Total energies calculated with SOC for different N\'eel-vector directions in G-type antiferromagnetic \CaFe{}.
$E_{\mathrm{cell}}$ is the energy of the 16-atom magnetic cell (four formula units).
To obtain $\Delta E$ per formula unit, we subtracted the mean energy of the symmetry-equivalent $[100]$ and $[010]$ states from each cell energy and divided by four before rounding.}
\label{tab:energy-cafeo2}
\begin{ruledtabular}
\renewcommand{\arraystretch}{1.5}
\begin{tabular}{*{3}{>{\centering\arraybackslash}p{0.29\linewidth}}}
N\'eel vector $\nvec$ & $E_{\mathrm{cell}}$ (eV/cell) & $\Delta E$ (meV/f.u.) \\
\hline
$[100]/[010]$ & $-105.1836$ & $0.0000$ \\ 
$[001]$ & $-105.1754$ & $2.0639$ \\ 
$[110]$ & $-105.1836$ & $0.0097$ \\ 
$[111]$ & $-105.1808$ & $0.7014$ \\ 
\end{tabular}
\end{ruledtabular}
\end{table}

\begin{table}[!htb]
\caption{Total energies calculated with SOC for different magnetization directions in ferromagnetic PtMnSb.
$E_{\mathrm{cell}}$ is the energy of the three-atom primitive cell (one formula unit).
We calculated $\Delta E$ per formula unit relative to $[111]$ before rounding the cell energies.
The last row gives the mean energy of the symmetry-equivalent $[100]$, $[010]$, and $[001]$ states.}
\label{tab:energy-ptmnsb}
\begin{ruledtabular}
\renewcommand{\arraystretch}{1.5}
\begin{tabular}{*{3}{>{\centering\arraybackslash}p{0.29\linewidth}}}
Magnetization direction $\nvec$ & $E_{\mathrm{cell}}$ (eV/cell) & $\Delta E$ (meV/f.u.) \\
\hline
$[111]$ & $-22.3465$ & $0.0000$ \\ 
$[110]$ & $-22.3464$ & $0.1355$ \\ 
$[100]/[010]/[001]$ & $-22.3464$ & $0.1253$ \\ 
\end{tabular}
\end{ruledtabular}
\end{table}

\subsection{Natural optical activity}
\label{sec:noa}

Let $\varepsilon_{ij}(\mathbf q,\omega)$ denote the time-reversal-even part of the relative permittivity.
For fields proportional to $e^{i(\mathbf q\cdot\mathbf r-\omega t)}$, the term linear in the photon wave vector $\mathbf q$ defines the natural optical activity (NOA) tensor~\cite{Tsirkin2018Te,Urru2025},
\begin{equation}
 \varepsilon_{ij}(\mathbf q,\omega)
 =\varepsilon_{ij}^{(0)}(\omega)+i\sum_k\gamma_{ijk}(\omega)q_k+O(q^2),
 \qquad \gamma_{ijk}=-\gamma_{jik}.
 \label{eq:noa-expansion}
\end{equation}
For propagation along $+z\parallel[001]$, the relevant component is
\begin{equation}
 \gamma_{xyz}(\omega)
 =\left.\frac{1}{2i}\frac{\partial}{\partial q_z}
 \bigl[\varepsilon_{xy}(\mathbf q,\omega)-\varepsilon_{yx}(\mathbf q,\omega)\bigr]
 \right|_{\mathbf q=\mathbf 0}.
 \label{eq:noa-xyz}
\end{equation}
Figure~4 of the main text shows the real part of the orbital interband contribution, $\mathrm{Re}\,\gamma_{xyz}^{\mathrm{inter,orb}}$ (in \AA).
We denote this quantity by $\mathrm{Re}\,\gamma_{xyz}$ below.

To evaluate Eq.~\eqref{eq:noa-xyz} for \CaFe{}, we modified VASP to compute the term linear in $q_z$ from velocity matrix elements between Bloch states~\cite{Tsirkin2018Te}.
With the N\'eel vector along $[100]$, we calculated the spectra with and without SOC on a $\Gamma$-centered $23^3$ $k$-point mesh.
For the spectrum with SOC in Fig.~4(c), we used \texttt{CSHIFT} $= 0.12$~eV.
For PtMnSb, we constructed a tight-binding model for each tilt $\delta=\pm2^\circ,\pm4^\circ,\pm6^\circ$ from $[110]$.
On a $15^3$ mesh, we generated 36 Wannier functions using Pt $(s,p,d)$, Mn $(s,d)$, and Sb $(p)$ orbitals as initial projections.
We evaluated the response by Wannier interpolation on a $100^3$ mesh using \texttt{postw90}, with photon energies from 0 to 4~eV in steps of 0.01~eV and a broadening of 0.05~eV.

\clearpage
\section{Estimates of the optical rotation angle}
\label{sec:rotation}

\reviewchange{Following Appendix~C of Ref.~\cite{Tsirkin2018Te}}, we estimate the optical rotation due to the time-reversal-even response linear in the photon wave vector.
For light propagating along $+z\parallel[001]$ with fields proportional to $e^{i(qz-\omega t)}$, we neglect linear birefringence and linear dichroism.
Using Eq.~\eqref{eq:noa-expansion}, we obtain the transverse wave equation to leading order in the spatial dispersion,
\begin{equation}
 q^2\begin{pmatrix} E_x \\ E_y \end{pmatrix}
 =k_0^2
 \begin{pmatrix}
 \varepsilon_\perp & iq\gamma_{xyz}\\
 -iq\gamma_{xyz} & \varepsilon_\perp
 \end{pmatrix}
 \begin{pmatrix} E_x \\ E_y \end{pmatrix},
 \qquad k_0=\omega/c .
 \label{eq:noa-wave}
\end{equation}
Here $\varepsilon_\perp$ is the transverse relative permittivity at $q=0$, and $\gamma_{xyz}$ has dimensions of length.
The circular eigenmodes $\mathbf e_\pm=(\hat{\mathbf x}\pm i\hat{\mathbf y})/\sqrt{2}$ satisfy
\begin{equation}
 q_\pm^2=k_0^2(\varepsilon_\perp\mp q_\pm\gamma_{xyz}),\qquad
 q_\pm\simeq k_0\sqrt{\varepsilon_\perp}\mp\frac{k_0^2}{2}\gamma_{xyz},
 \label{eq:noa-splitting}
\end{equation}
where the second expression retains the leading correction in $\gamma_{xyz}$.
For linearly polarized light, the rotation angle after propagation over a distance $L$ is half the relative phase accumulated by the two circular modes.
Taking positive rotation from $+x$ toward $+y$, we obtain
\begin{equation}
 \theta_z=\frac{L}{2}\,\mathrm{Re}(q_- - q_+)=L\rho_z,\qquad
 \rho_z=\frac{\omega^2}{2c^2}\,\mathrm{Re}\,\gamma_{xyz}(\omega),
 \label{eq:rotation}
\end{equation}
where $\rho_z$ is the rotatory power.

For both materials we take $L=20$~nm, close to the thickness of a PtMnSb film reported in \reviewchange{Fig.~4 of Ref.~\cite{Krieft2020}}.
Our single-pass estimates include only the orbital interband contribution and neglect interface reflections.
For \CaFe{} with $\nvec\parallel[100]$, $\mathrm{Re}\,\gamma_{xyz}\simeq-0.03$~\AA\ at $\hbar\omega=3.8$~eV gives \reviewchange{$\theta_z\simeq-11\,\mu\mathrm{rad}$} from Eq.~\eqref{eq:rotation}.
The diagonal mirror combined with time reversal gives \reviewchange{$\theta_z\simeq+11\,\mu\mathrm{rad}$} for $[010]$.
For PtMnSb at $\hbar\omega=0.56$~eV, tilts of $\delta=\pm6^\circ$ from $[110]$ give $\mathrm{Re}\,\gamma_{xyz}\simeq\pm4.17$~\AA\ and hence \reviewchange{$\theta_z\simeq\pm34\,\mu\mathrm{rad}$}.

\clearpage
\section{Material candidates}
\label{sec:screening}

Our high-throughput screening of MAGNDATA~\cite{Gallego2016} and the NJU database~\cite{ZhouNJU} identified 437 three-dimensional collinear magnetic structures that satisfy the symmetry criteria for relativistic chirality.
Table~\ref{tab:soc-candidates} lists the 136 candidates from MAGNDATA and 301 from NJU.
Each candidate belongs to one of the ten angular response classes in Fig.~\ref{fig:spheres}.
For each entry, the last two columns of Table~\ref{tab:soc-candidates} give the moment direction $\nvec$ in the ground state and the leading term in $\chirel(\lambda,\nvec)$.
Substituting the listed direction into this term shows whether symmetry allows chirality at that orientation or requires a rotation of the moments.

Of the 437 structures, 74 possess \reviewchange{$\mathcal T\tau$} symmetry.
Each material name is followed by the database and entry ID, with a link to the source record.
The classification depends on the crystal phase, magnetic order, and moment direction.
\begingroup
\hypersetup{urlcolor=black}
\setlength{\tabcolsep}{1.35pt}
\setlength{\LTcapwidth}{\linewidth}
\setlength{\LTpre}{10pt}
\setlength{\LTpost}{12pt}
\setlength{\LTleft}{0pt}
\setlength{\LTright}{0pt}
\footnotesize
\renewcommand{\arraystretch}{1.89}
\begin{longtable}{@{\extracolsep{\fill}}lccccl@{}}
\caption[Relativistic chirality in 437 three-dimensional collinear magnetic structures]{%
Symmetry and relativistic chirality of 437 three-dimensional collinear magnetic structures.
SPG denotes the spin point group, $G$ its spatial projection, and MPG the magnetic point group with SOC for the listed moment direction.
The symbols ${}^{\bar{1}}1$ in the SPG and $1'$ in the MPG denote time reversal  ($\mathcal T$).
The moment axis $\mathbf n$ is given by its direction ratios in the Cartesian frame of Table~I in the main text.
The last column gives the leading symmetry-allowed term in $\chi^{\mathrm{rel}}$.
The materials marked in blue indicate that the corresponding crystal phases have been synthesized experimentally.
Blue entries in the $\mathbf n$ column indicate that the magnetic ground state has been determined experimentally.
The materials marked in red (red underline) exhibit finite  relativistic chirality for the listed moment direction.%
}\label{tab:soc-candidates}\\
\catalogueRule\candidateHead\catalogueMid
\endfirsthead
\multicolumn{6}{@{}l@{}}{\textit{Table~\thetable\ (continued)}\qquad Candidate magnetic structures}\\[4pt]
\catalogueRule\candidateHead\catalogueMid
\endhead
\catalogueMid
\multicolumn{6}{@{}r@{}}{\scriptsize\itshape Continued on next page}\\
\endfoot
\catalogueRule
\endlastfoot
\NJUentry{039528}{\crystalPhase{Br$_{7}$FeSe}} & ${}^{\bar{1}}m\mkern1mu {}^{\infty m}1$ & $m$ & $m$ & $(1,0,0)$ & $\chiCs$ \\
\NJUentry{429816}{\crystalPhase{Li$_{2}$MnSnS$_{4}$}} & ${}^{\bar{1}}m\mkern1mu {}^{\infty m}1$ & $m$ & $m$ & $(0.0001,0,-1)$ & $\chiCs$ \\
\MAGentry{0.722}{\crystalPhase{Mn$_{4}$Nb$_{2}$O$_{9}$}} & ${}^{\bar{1}}m\mkern1mu {}^{\infty m}1$ & $m$ & $m$ & $(0.0484,0,-1)$ & $\chiCs$ \\
\NJUentry{200680}{\crystalPhase{Na$_{2}$CoGeO$_{4}$}} & ${}^{\bar{1}}m\mkern1mu {}^{\infty m}1$ & $m$ & $m$ & $(0.0023,0,1)$ & $\chiCs$ \\
\NJUentry{168320}{BiFeO$_{3}$} & ${}^{1}m\mkern1mu {}^{\infty m}1$ & $m$ & $m'$ & $(1,0,-0.0009)$ & $\chiCs$ \\
\NJUentry{006179}{\crystalPhase{CCuO$_{3}$}} & ${}^{1}m\mkern1mu {}^{\infty m}1$ & $m$ & $m'$ & $(1,0,0.1554)$ & $\chiCs$ \\
\NJUentry{095439}{Ca$_{2}$CoO$_{3}$} & ${}^{1}m\mkern1mu {}^{\infty m}1$ & $m$ & $m'$ & $(0.0379,0,1)$ & $\chiCs$ \\
\NJUentry{069869}{CaClFeO$_{2}$} & ${}^{1}m\mkern1mu {}^{\infty m}1$ & $m$ & $m$ & $(0,1,0)$ & $\chiCs$ \\
\end{longtable}
\endgroup

\clearpage
\bibliography{SM}